\documentclass{iopjournal}
\usepackage{ragged2e}
\usepackage{lmodern}
\AtBeginDocument{\justifying}
\AtBeginEnvironment{abstract}{\justifying}

\usepackage{amsfonts}
\expandafter\let\csname equation*\endcsname\relax
\expandafter\let\csname endequation*\endcsname\relax
\usepackage{amsmath}

\usepackage{enumitem}
\usepackage{nicefrac}

\usepackage{caption, subcaption} % You need to include these packages in your document's preamble
\usepackage{tabularx}
\usepackage{booktabs} % For better looking horizontal line
\usepackage{threeparttable} % Table notes matching table width

\usepackage{siunitx}
\usepackage{textcomp}
\usepackage{gensymb}
\usepackage{parskip}
\usepackage{placeins} % \FloatBarrier

\usepackage[numbers,square,comma,sort&compress]{natbib}

\graphicspath{{figures/}}

\begin{document}

\articletype{Paper}

\title{PET motion correction using manifold learning-based dynamic MR imaging in simultaneous cardiac PET/MR: A feasibility study}

\author{Ismaël B.G. Mounime$^{\dagger \ddagger \#}$, Thibault Marin$^{\dagger \#}$\orcid{0000-0002-8669-1003}, Wonil Lee$^{\dagger \#}$, Paul K. Han$^{\dagger \#}$, Yanis Djebra$^{\dagger \#}$, Pietro Gori$^{\ddagger}$, Elsa Angelini$^{\ddagger}$, Georges El Fakhri$^{\dagger \#}$, Chao Ma$^{\dagger \#}$}

\fancyhead[R]{Mounime {\it et al}\ }

\affil{$^{\dagger}$Department of Radiology and Biomedical Imaging, Yale School of Medicine, New Haven, CT, USA}

\affil{$^{\#}$Yale Biomedical Imaging Institute, Yale School of Medicine, New Haven, CT, USA}

\affil{$^{\ddagger}$ LTCI, Télécom Paris, Institut Polytechnique de Paris, Paris, France}


\begin{abstract}
\textit{Objective:} Patient motion remains a major challenge in cardiac Positron Emission Tomography (PET) imaging, often leading to degraded image quality and inaccurate quantitative measurements. Simultaneous PET/Magnetic Resonance (MR) scanners offer a unique opportunity to combine the strengths of dynamic MR imaging and PET to improve image quality in cardiac imaging. This work aims to develop a simultaneous PET/MR imaging framework that leverages continuously acquired dynamic MR data for cardiac PET motion correction.

\textit{Approach:} Undersampled MR data are acquired concurrently with PET and reconstructed into high-frame-rate dynamic MR images by exploiting the spatiotemporal redundancy of dynamic MR data using a manifold-based MR reconstruction model. The reconstructed dynamic MR images are binned into respiratory and cardiac motion phases according to the liver position and electrocardiogram signals. Displacement fields are then estimated from the MR images in different bins and applied to gated PET reconstructions to produce motion-corrected images. Additionally, Extracellular Volume (ECV) maps are estimated from the dynamic MR images based on the physical model of MR signals.

\textit{Results:} Simultaneous PET/MR acquisition was performed on a healthy subject  to demonstrate the feasibility of the proposed method. A numerical simulation experiment was carried out to further quantitatively evaluate the performance. In the simulation, the proposed MR-based motion correction for cardiac PET yielded a lower myocardial normalized root mean squared error (NRMSE) and a higher contrast recovery than the PET-based method. The in vivo experimental results show that both motion correction methods increased the target-to-background and contrast-to-noise ratios relative to uncorrected images, with the highest values for the MR-based method. Besides motion fields, the estimated 3D ECV maps show good visual agreement  with the reference 2D Modified Look-Locker Inversion recovery (MOLLI) method.

\textit{Significance:} These results support the feasibility of using high-frame-rate MR for both cardiac PET motion correction and cardiac MR parametric mapping.
\end{abstract}

\footnote{Mounime and Marin are the co-first authors of the work. Marin (thibault.marin@yale.edu) and Ma (chao.ma.cm2943@yale.edu) are the co-corresponding authors of the work.}

\section{Introduction}\label{sec:intro}

Positron Emission Tomography (PET) is a highly sensitive molecular imaging technique that enables noninvasive assessment of physiological and biochemical processes in vivo. Its quantitative capabilities make PET particularly valuable for cardiac imaging, where accurate measurements of tracer uptake are critical for diagnosis and therapy monitoring. However, motion is a major contributor to image-quality degradation in PET\@. In cardiac imaging, motion originates from several sources, each with distinct characteristics~\citep{Mohammadi2022}.  Respiratory and cardiac motion are typically gradual and quasi-periodic, whereas patient motion, including cardiac creep and involuntary or voluntary motion, can be abrupt or gradual and is usually non-periodic.  Respiratory and cardiac motion are non-rigid, while patient motion can be rigid or non-rigid.  These motions result in blurring and distortions in images, which in turn degrade quantitation, the assessment of cardiac perfusion and wall thickness, and the ability to evaluate cardiac motion.  In PET/MR, motion may additionally cause a misalignment between the PET emission data and the MR images used to estimate attenuation maps, resulting in attenuation-correction errors in addition to blurring.

Numerous methods have been proposed to mitigate the effect of cardiac motion on image quality in PET\@. PET-based methods typically perform motion correction in three steps: binning the PET data according to motion phases, estimating deformations between motion phases and a reference phase, and applying motion correction, either as part of the image reconstruction procedure or post-reconstruction of gated PET images~\citep{marin_motion_2020, rahmim_four-dimensional_2009}. Binning the PET data into different respiratory and cardiac phases can be performed using the raw PET data itself (e.g., by analyzing the center of mass~\citep{kesner_respiratory_2009, sun_body_2019, lu_data-driven_2019}) or indirectly by using surrogate signals such as respiratory belts, electrocardiogram (EKG), and optical tracking devices~\citep{jin_evaluation_2013, fulton_correction_2002, montgomery_correction_2006, yu_event-by-event_2016}. However, determining respiratory motion phases can be challenging because external motion-tracking systems may not capture complex respiratory patterns, and data-driven methods, such as center-of-mass approaches, are subject to noise and limited accuracy. Estimation of deformation between motion phases and a reference phase is performed using image registration, typically using a non-rigid (e.g., B-spline) deformation model. Motion estimation using PET data alone also faces difficulties due to the low count statistics in each motion phase and the lack of anatomical detail in PET images. In practice, performing non-rigid registration on highly noisy PET images in each motion phase requires finding a trade-off between applying sufficient smoothing to mitigate noise and preserving the motion information~\citep{ouyang_magnetic_2013, petibon_mr-based_2019}.

Recent advances in simultaneous PET/MR imaging provide unique opportunities to leverage the high-resolution of MR images with superior soft-tissue contrasts to improve PET motion correction. A common approach for MR-based PET motion correction is to bin the $k$-space data using navigator or surrogate signals to reconstruct images at different motion phases and then estimate motion fields via image registration~\citep{petibon_cardiac_2013, huang_motion_2014, catana_motion_2015, gillman_pet_2017, kustner_mr-based_2017, petibon_mr-based_2019}. However, these methods often rely on the assumption of pseudo-periodic motion, which does not hold in certain cases of arrhythmia or irregular breathing patterns. They also have limited capability to capture real-time dynamics due to the relatively slow imaging speed. We have previously presented a method~\citep{marin_motion_2020} that uses a low-rank constrained image reconstruction method~\citep{liang_spatiotemporal_2007, zhao_image_2012} to recover dynamic 3D MR images at high frame rates to capture irregular respiratory motion and sporadic bulk motion for PET motion correction in PET/MR\@. A common feature of these MR-based motion correction methods is they rely on dedicated MR sequences to obtain dynamic images for motion-field displacement estimation, which arguably increases the acquisition time of the PET/MR scan.

This work presents a manifold learning-based dynamic MRI method for cardiac PET motion correction and  mapping myocardial extracellular volume (ECV), an emerging biomarker for quantitative assessment of myocardial tissue fibrosis~\citep{lee2025free, haaf2016cardiac}, using a single MR scan with continuous acquisition and mid-scan contrast injection. We used the Linear Tangent Space Alignment (LTSA) model~\citep{djebra_manifold_2023} to reconstruct high-resolution, high-frame-rate 3D dynamic MR images from highly undersampled $(\mathbf{k},t)$-space data by leveraging the low-dimensional manifold structure of the dynamic MR images. The LTSA method is a nonlinear generalization of the low-rank model and further reduces the number of unknowns and improves the image reconstruction quality over the low-rank method~\citep{djebra_manifold_2023,lee2025free}.  Compared to our previous low-rank based method for respiratory motion correction in PET~\citep{marin_motion_2020}, the LTSA method can achieve dynamic MR with a higher frame rate to capture both cardiac and respiratory motion as well as MR contrast changes. This allows us to estimate motion fields for PET motion correction and ECV maps for myocardial tissue characterization in a single MR acquisition, and thus can improve the practical utility of PET/MR motion correction.

After the LTSA-based image reconstruction, the dynamic MRI images were used to track respiratory motion, and the simultaneously acquired EKG signals were used to determine cardiac motion phases. Non-rigid registration was then performed between MR images at each phase to obtain motion fields. The simultaneously acquired PET list-mode data were binned into sinograms and gated Ordered-Subsets Expectation Maximization (OSEM) reconstruction was performed at each motion phase~\citep{hudson_accelerated_1994}. Finally, the MR-based motion fields were applied to correct for both cardiac and respiratory motion in the gated PET images. We demonstrate the feasibility of the proposed approach through an in vivo $4$-[$^{18}$F]fluorophenyltriphenylphosphonium ($^{18}$F-TPP$^+$) PET/MR imaging experiment~\citep{Bijari2025} conducted on a healthy subject using a 3T simultaneous PET/MR scanner. ECV maps were estimated from the reconstructed pre- and post-contrast inversion recovery images~\citep{lee2026free} and compared with those acquired using the reference 2D breath-holding Modified Look-Locker Inversion recovery (MOLLI) method~\citep{messroghli2004modified}.

\section{Methods}\label{sec:methods}
\subsection{In vivo PET/MR data acquisition}\label{ssec:data}
\begin{figure}[ht]
  \centering
  \centerline{\includegraphics[width=0.8\textwidth]
  {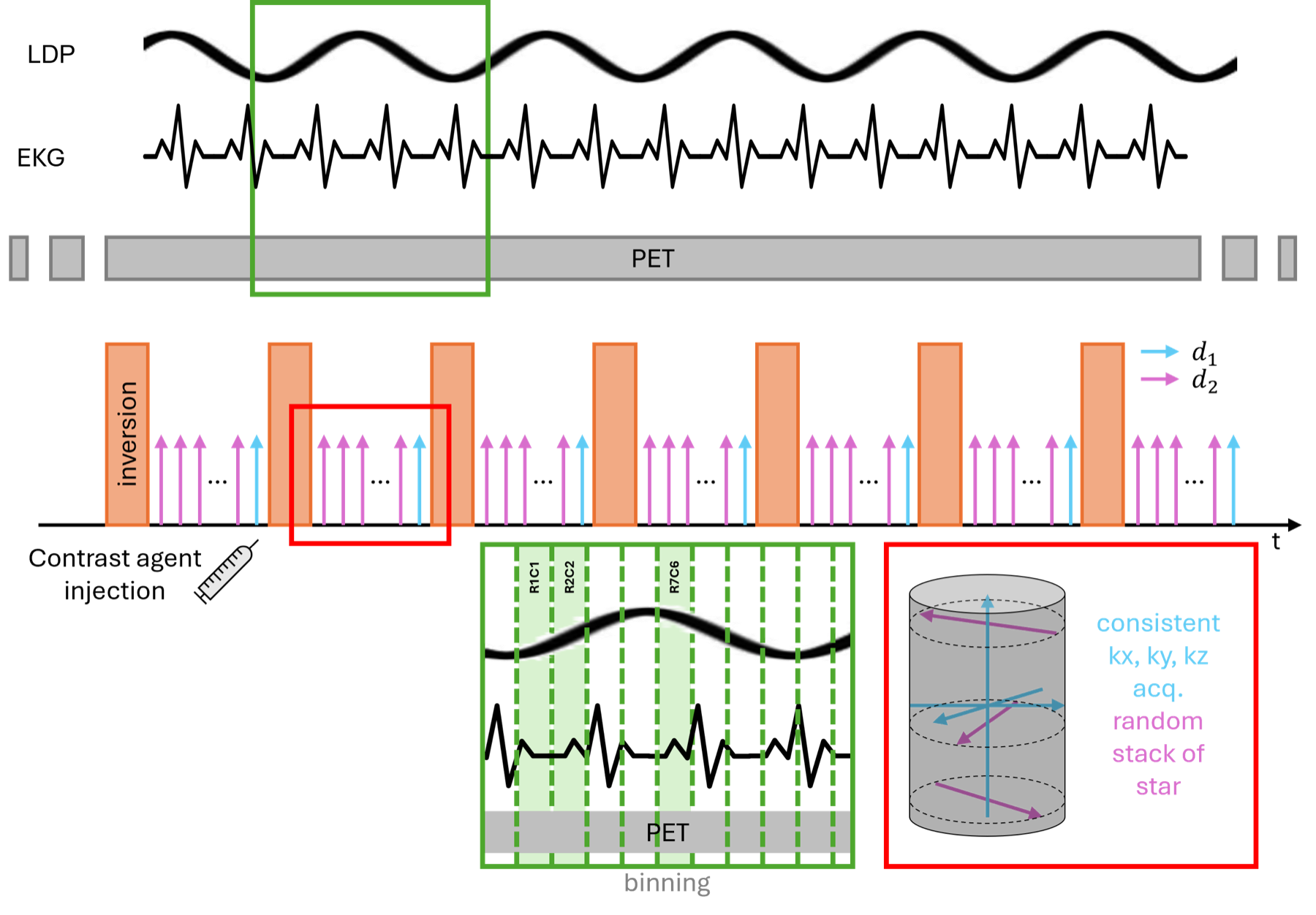}}
  \caption{\label{fig:acq}Acquisition schematic. Simultaneous PET/MR is acquired along with an EKG\@. The MR raw data is comprised of two datasets: $d_1$ is acquired every 6 TRs along the $k_x$, $k_y$, and $k_z$ directions across the center of the $k$-space and is used to estimate temporal basis; and $d_2$ consists of $5$ $k$-space lines acquired  in 5 TRs along a random stack-of-stars trajectory and is used to reconstruct dynamic MR images. Contrast agent was injected $5$~min after the beginning of the scan. PET data were acquired for a longer time but we only focus on the events collected during the MR acquisition. (Notations: LDP: Liver dome position, EKG: electrocardiogram.)}
\end{figure}

Experiments were performed on one healthy subject (male) under a study protocol approved by the local institutional review board (IRB)\@. A 3T~PET/MR scanner (Biograph mMR, Siemens Healthcare, Erlangen, Germany) was used for imaging with a body coil for transmission and spine and surface coils for reception. The overall acquisition scheme is shown in Figure~\ref{fig:acq}.

An inversion recovery sequence with continuous spoiled gradient-recalled echo (SPGR) readouts was used for MR data acquisition. A contrast agent (Dotarem, $0.1$~mmol/kg) was injected $5$~min after the start of the scan.   Imaging parameters were: field-of-view (FOV)~$=304\times304\times144$~mm$^3$, voxel size~$=~1.9\times1.9\times4.5$~mm$^3$, TR/TE~$=~5.2/2.0$~ms, FA~$=~5$°, inversion pulse spacing~$=~1.2$~s, and the total imaging time $=~12$~min.  The $(\mathbf{k},t)$-space data were split into training and imaging datasets and acquired in an interleaved fashion at a frame rate of~$31.2$~ms (i.e., $6$ TRs). In each frame, the training dataset (denoted as $d_1$) consisted of $3$ $k$-space lines along the $k_x$, $k_y$, and $k_z$ directions across the center of the $k$-space that were acquired in one TR\@. The imaging dataset (denoted as $d_2$) consisted of sparse $(\mathbf{k},t)$-space data along a stack-of-stars trajectory~\citep{han_freebreathing_2022, lee2026free} with 5 random $\mathbf{k}$-space lines acquired in $5$ TRs.

The PET acquisition was performed using $^{18}$F-TPP$^+$ (Bolus $8.0$~mCi + Infusion $2.0$~mCi dissolved in $72$~ml saline, infusion rate $0.6$~ml/min). This tracer has been used for in vivo measurements of mitochondrial membrane potential ($\Delta\Psi_m$). The total PET scan lasted $2$~h. For this project, we used only the PET coincidences collected simultaneously with the $12$~min MR acquisition.

\subsection{Linear Tangent Space Alignment (LTSA) model for dynamic MRI reconstruction}\label{ssec:ltsa}
We model the measured dynamic MR data at $k$-space location $\mathbf{k}\in\mathbb{R}^3$ and time $t$ as follows:
\begin{equation}
d(\mathbf{k}, t) = \int_\mathcal{V} x(\mathbf{r}, t) e^{-i2\pi\mathbf{k}\cdot \mathbf{r}}d\mathbf{r} + \varepsilon(\mathbf{k}, t),
\label{eq:signal_model}
\end{equation}
where $x(\mathbf{r}, t)\in\mathbb{C}$ denotes the image intensity at location $\mathbf{r}\in\mathbb{R}^3$ and time $t$ in volume $\mathcal{V}$, and $\varepsilon(\mathbf{k}, t)$ is the measurement noise (assumed to be i.i.d. Gaussian).

The dynamic images $x(\mathbf{r}, t)$, in the discretized case, can be written as a Casorati matrix, by stacking as columns the vectorized version of each temporal frame:
\begin{equation}
  \mathbf{X} = \begin{bmatrix}x(\mathbf{r}_1, t_1) &\cdots &x(\mathbf{r}_1, t_{N}) \\
\vdots &\ddots &\vdots \\
x(\mathbf{r}_M, t_1) &\cdots &x(\mathbf{r}_M, t_{N})\end{bmatrix}.
\label{eq:LR_Casorati}
\end{equation}
where $\mathbf{X} \in \mathbb{C}^{M\times N}$, with $M$ the number of voxels in the volume and $N$ the number of acquired temporal frames.

Substituting Eq.~\eqref{eq:LR_Casorati} to Eq.~\eqref{eq:signal_model} yields:
\begin{equation}
\mathbf{d} = \mathbf{\Omega}(\mathbf{F}_s\mathbf{X}) + \boldsymbol{\varepsilon},
\label{eq:forward_model}
\end{equation}
where $\mathbf{d}$ is a vector containing the measured data from all coils, $\mathbf{\Omega}$ denotes the sparse sampling operator in the $(\mathbf{k},t)$-space, $\mathbf{F}_s$ is the spatial domain Discrete Fourier Transform (DFT), and $\boldsymbol{\varepsilon}$ is a vector containing the noise of the measured data.

The Linear Tangent Space Alignment (LTSA) model~\citep{djebra_manifold_2023, ma_joint_2023} assumes high-dimensional dynamic MR images to lie on a low $D$-dimensional manifold. Approximating the structure of the manifold by its tangent subspaces allows to leverage the subspace model in local neighborhoods and unfold the nonlinear manifold. According to the LTSA model, the dynamic images in the $q$-th neighborhood (i.e., $\mathbf{X}_q \in \mathbb{C}^{M \times N_q}$, $q=1, \dots, Q$) that are grouped temporally by a frame selection operator $\boldsymbol{\Pi}_q \in \mathbb{C}^{N_q \times N}$ can be expressed as follows:
\begin{equation}
     \mathbf{X} = \sum_{q=1}^Q \mathbf{X}_q \boldsymbol{\Pi}_q =  \sum_{q=1}^Q \mathbf{T} \mathbf{L}_q\mathbf{\Phi}_q^{\text{T}}\boldsymbol{\Pi}_q,
\label{eq:LTSA_image}
\end{equation}
where $\mathbf{T} \in \mathbb{C}^{M \times (D+1)}$ denotes the global coordinates of the manifold, shared across all neighborhoods, $\mathbf{L}_q \in \mathbb{C}^{(D+1) \times (D+1)}$, denotes the linear transformation matrix aligning the local coordinates to the global ones for neighborhood $q$, and $\mathbf{\Phi}_q\in\mathbb{C}^{N_q \times (D+1)}$ the corresponding temporal basis.

Using the MR signal model defined in Eq.~\eqref{eq:forward_model}, we formulate the image reconstruction problem as the following constrained optimization problem:
\begin{align}
\begin{split}
  \arg \min_{\mathbf{T}, \mathbf{L}} &
  \frac{1}{2} \left\| \mathbf{\Omega}\left(\mathbf{F}_s\sum_{q=1}^{Q} \mathbf{T} \mathbf{L}_q \mathbf{\Phi}_q^{\text{T}} \mathbf{\Pi}_q\right) - \mathbf{d}\right\|_2^2 +
    \lambda_{T} \left\| \boldsymbol{\mathcal{D}}(\mathbf{T})\right\|_1
    \\ & +
    \lambda_{L}\left\| \operatorname{vec}(\mathbf{L})\right\|_1 + \frac{\mu_T}{2}\left\| \mathbf{T} \right\|_F^2 + \frac{\mu_L}{2}\left\|\mathbf{L}\right\|_F^2,
\label{eq:LTSA_loss}
\end{split}
\end{align}
where $\mathbf{\Omega}$ is a stack-of-stars $(\mathbf{k},t)$-space sampling operator, $\mathbf{F}_s$ the Non-Uniform Fast Fourier Transform (NUFFT) operator~\citep{fessler_nonuniform_2003}, $\left\| \cdot \right\|_F$ the Frobenius norm, $\boldsymbol{\mathcal{D}}$ the finite difference operator, and $\mathbf{L} = [\mathbf{L}_1, \ldots, \mathbf{L}_Q] \in \mathbb{C}^{(D+1)\times Q(D+1)}$. In addition to the data fidelity term, a total variation penalty is added to promote smoothness in the global coordinates $\mathbf{T}$ as well as a sparsity constraint on the $\mathbf{L}$ matrix. The last two terms of the cost function are $\ell_2$-norm regularization terms, added to improve numerical stability. The cost function in Eq.~\eqref{eq:LTSA_loss} extends the one used by~\citet{djebra_manifold_2023} by enforcing sparse linear transform matrices $\mathbf{L}$, in order to better select the tangent spaces to be aligned, leading to improved reconstructions~\citep{mounime2024sparsity}. The temporal basis $\mathbf{\Phi}_q$ can be estimated directly from the acquired training data in Figure~\ref{fig:acq} via Singular Value Decomposition (SVD) as in~\citet{djebra_manifold_2023}. The optimization problem can be solved using a nested Alternating Direction Method of Multipliers (ADMM)~\citep{boyd_distributed_2010} detailed in Appendix~\ref{app:l1_ltsa}. After image reconstruction, pre- and post-contrast $T_1$ and ECV maps are estimated using the process detailed in Appendix~\ref{app:t1_mapping}.

\subsection{PET image reconstruction}\label{ssec:pet_recon}
PET image reconstruction is performed using the OSEM algorithm~\citep{hudson_accelerated_1994}, an accelerated implementation of the Maximum-Likelihood Expectation Maximization (MLEM) algorithm~\citep{Shepp1982, lange_em_1984}. The system matrix $\mathbf{A}$ in the MLEM update formulation in Eq.~\eqref{eq:MLEM_update} is decomposed into the product of corrections (attenuation and detector sensitivities), and geometric PET projection~\citep{siddon_fast_1985}. The gated images were reconstructed with $12$ subsets and $5$ iterations.
The original scanner-provided Dixon-based MR attenuation map ($\mu$-map) was deformed with displacement fields estimated from cardiac-averaged gated PET images.
It was acquired during a single breath-hold of approximately $8$~s and is therefore representative of only one respiratory state, while the heart appears in it as an average over all cardiac phases, from which no cardiac-phase-specific attenuation can be derived.
The map was assigned to the nearest respiratory gate, gate $1$, and used unchanged for that gate.
The displacement fields were obtained with the same registration method as described in Section~\ref{ssec:registration}.
Each gate-specific $\mu$-map was then forward-projected to compute the corresponding attenuation correction factors (ACF) and OSEM sensitivity images.
Random events are also accounted for using the delayed-window method~\citep{brasse_correction_2005}. With $p$ the measured data, $\boldsymbol{\lambda}^n$ the reconstructed image at iteration $n$, $\mathbf{A}$ the forward model and $\boldsymbol{b}$ the correction for randoms, we use the following MLEM update formula for pixel $j$:
\begin{equation}
     \boldsymbol{\lambda}_j^{n+1} = \frac{\boldsymbol{\lambda}_j^n}{\sum_{i=1}^M a_{ij}}\sum_{i=1}^M\frac{a_{ij}p_i}{\sum_{l=1}^{N} a_{il}\lambda_l^{n} + b_i},
\label{eq:MLEM_update}
\end{equation}

\subsection{Motion field estimation}\label{ssec:registration}
The dynamic MR images reconstructed using the LTSA model were binned into different respiratory-cardiac ($r,c$) phases. Respiratory phases were determined by tracking the liver dome in the reconstructed dynamic MR images. According to the pixel range covered by the liver dome, which was roughly $9$ pixels in PET, $9$ phases were used to account for respiratory motion ($R=9$). From a simultaneously acquired EKG, the time between two R-peaks was divided into $10$ cardiac phases ($C=10$), which was selected to adequately sample the cardiac cycle while maintaining sufficient signal for registration, leading to a total of $90$ motion phases. The PET sinograms were also temporally binned according to the estimated motion phases from the MR\@.

Registration was performed on the reconstructed post-contrast MR images using the Advanced Normalization Tools (ANTs) software~\citep{Tustison2014}. A $T_1$ mapping procedure described in Appendix~\ref{app:t1_mapping} was used to select an optimal inversion time (TI) providing the best contrast between the blood pool and the myocardium, helping the registration to capture the motion changes between different phases. The reference phase was chosen as r4c1, corresponding to the middle of respiratory motion to reduce the maximum displacement and the end-diastole of cardiac motion. End-diastole is often chosen to show anatomical structures in MR, where the myocardium appears thinnest.  In addition, cardiac motion is often negligible in the diastole phase for PET, which lasts about 60\% of a complete heartbeat.
Therefore, motion correction using end-diastole as reference would produce images closest to those without motion correction.

All other motion phases were registered to the reference volume using a two-step affine + symmetric normalization (SyN) diffeomorphic deformable transformation. A first gross alignment using three resolutions was used, optimized respectively over $100$, $60$, and $40$ steps followed by a second, longer one, using five resolutions optimized over $1000$, $500$, $250$, $250$, and $100$ iterations. The remaining registration parameters were set to flow\_sigma = 3, total\_sigma = 0, and grad\_step = 0.2. Mutual-information-based similarity was used for both the affine and deformable stages (aff\_metric = ``Mattes'', syn\_metric = ``Mattes''), with syn\_sampling = 32. Registration using the same pipeline was also performed directly on gated PET images
and used in the rest of the paper as a comparison method. This two-step registration procedure was chosen to optimize the performance of the PET-based motion correction method, which suffered from the low SNR of the gated reconstruction. Note that the deformation fields were not constrained to preserve activity.

The PET and MR coordinate systems were aligned using the coordinate information extracted from the DICOM files produced by the scanner. Composite displacement fields were obtained from the ANTs registration results. As the FOV were different between the MR (acquired in short-axis view) and the PET acquisition (axial view), an additional resampling of the displacement fields obtained from the MR was needed to correct the motion in the coordinates of PET\@. Resampling of displacement fields and images from one FOV to another was performed to compare the results across all possible views.

\subsection{Numerical simulation experiment}\label{ssec:numerical_exp}
It is generally difficult to evaluate error in PET images using in vivo data. To this end, we used the XCAT software~\citep{Segars2010} to build a dynamic phantom with realistic respiratory and cardiac motions. The phantom included realistic MR tissue properties (i.e., $T_1$ and proton density)~\citep{Bojorquez2017} as well as tracer uptake values for various organs, including the myocardium, lungs, liver, muscle, and blood pool. The software was configured to simulate a 3D volume of $512\times512\times512$ voxels  with a voxel size of $1.0\times1.0\times1.0$~mm$^3$. The ground truth PET image was chosen as the noiseless reconstruction of the reference motion phase with $276\times276\times127$ voxels and a voxel size of $2.0\times2.0\times2.0$~mm$^3$ to match the axial FOV of the PET scanner. Poisson noise was added in the sinogram domain to produce noisy PET images for each motion phase, with a noise level matched to the in vivo data. Scatter was not simulated due to the long computation time required by Monte Carlo simulations. MR $(\mathbf{k},t)$-space data were simulated using the timing and physio-signals recorded from the in vivo experiment and the same acquisition scheme as described in Section~\ref{ssec:data}. The spatial encoding matrix size of the dynamic MR images was $320\times320\times32$; the voxel size was $1.9\times1.9\times4.5$~mm$^3$; and the total number of frames was $20,000$, all matching the in vivo experiment.

LTSA-based image reconstruction was performed to reconstruct dynamic MR images with the following hyperparameters: 10 neighborhoods based on the simulated  EKG signal, $D=30$, $\lambda_T = 10^{-6}$, $\mu_T = 10^{-5}$, and $\mu_L = 10^{-4}$. The reconstructed MR images and gated-PET images were used to estimate the displacement field using the pipeline described in Section~\ref{ssec:registration} but with a one-step affine + SyN deformable transformation. The MR- and PET-based motion corrected images were obtained by temporal averaging of PET gates incorporating motion estimated from MR and PET respectively. The attenuation was deformed the same way to avoid attenuation mismatch. Motion-corrected images were compared with the ground truth qualitatively and quantitatively using Normalized Root Mean Squared Error (NRMSE), Target-to-Background Ratio (TBR), Contrast-to-Noise Ratio (CNR), and contrast recovery. The NRMSE is normalized by the root mean square (RMS) of the reference image within the corresponding region.

\subsection{Implementation}\label{ssec:implementation}
The image reconstruction algorithm was implemented on Graphics Processing Units (GPUs) using Python and the CuPy library~\citep{okuta_cupy_2017} with custom LTSA kernels implemented using the Compute Unified Device Architecture (CUDA)\@. The solver was based on the SigPy framework~\citep{ong_sigpy_2019}, and the mrrt.nufft package\footnote{available at \url{https://github.com/mritools/mrrt.nufft}} was used to perform NUFFT on GPU. All image reconstruction and processing tasks were conducted on a dual-socket system equipped with two  AMD EPYC 7763 64-Core processors, providing 128 physical CPU cores and 256 hardware threads. The CPUs operate over a frequency range of 1.5--3.53~GHz. The system was also equipped with eight NVIDIA A100-SXM4 GPUs, each equipped with $80$~GB of memory. LTSA-based MR image reconstructions were performed coil-by-coil, over four of the GPUs, and later combined using an SVD-based approach as in our previous work~\citep{lee2025free,lee2026free}, which assumes the coil sensitivities do not change over time. The total processing time was about $7$~h when the tasks were parallelized on 4 GPUs and 32 CPU threads.

The hyperparameters for LTSA image reconstruction of the in vivo data were: $D=20$, 40 neighborhoods with 20 before the contrast injection and 20 after determined by the simultaneously acquired EKG signal,  $\lambda_T=2\times10^{-11}$, $\lambda_L=10^{-12}$, $\mu_T=10^{-7}$, and $\mu_L=10^{-12}$. The optimization was carried out using 20 iterations for the main ADMM loop and 10 iterations for the nested ADMM loop when updating $\mathbf{L}$. The hyperparameters for the LTSA image reconstruction of the numerical simulation data were: $D=30$, 10 neighborhoods determined by the simulated EKG signal, $\lambda_T=10^{-6}$, $\mu_T=10^{-5}$, and $\mu_L=10^{-4}$. The number of iterations was the same. The differences were mainly due to the scaling difference between the in vivo and simulation data. These parameters were selected in an ad hoc way.

\section{Results}\label{sec:results}
\subsection{Motion estimation}\label{ssec:res_moest}
\begin{figure}[ht]
  \centering
  \centerline{\includegraphics[width=\textwidth]
  {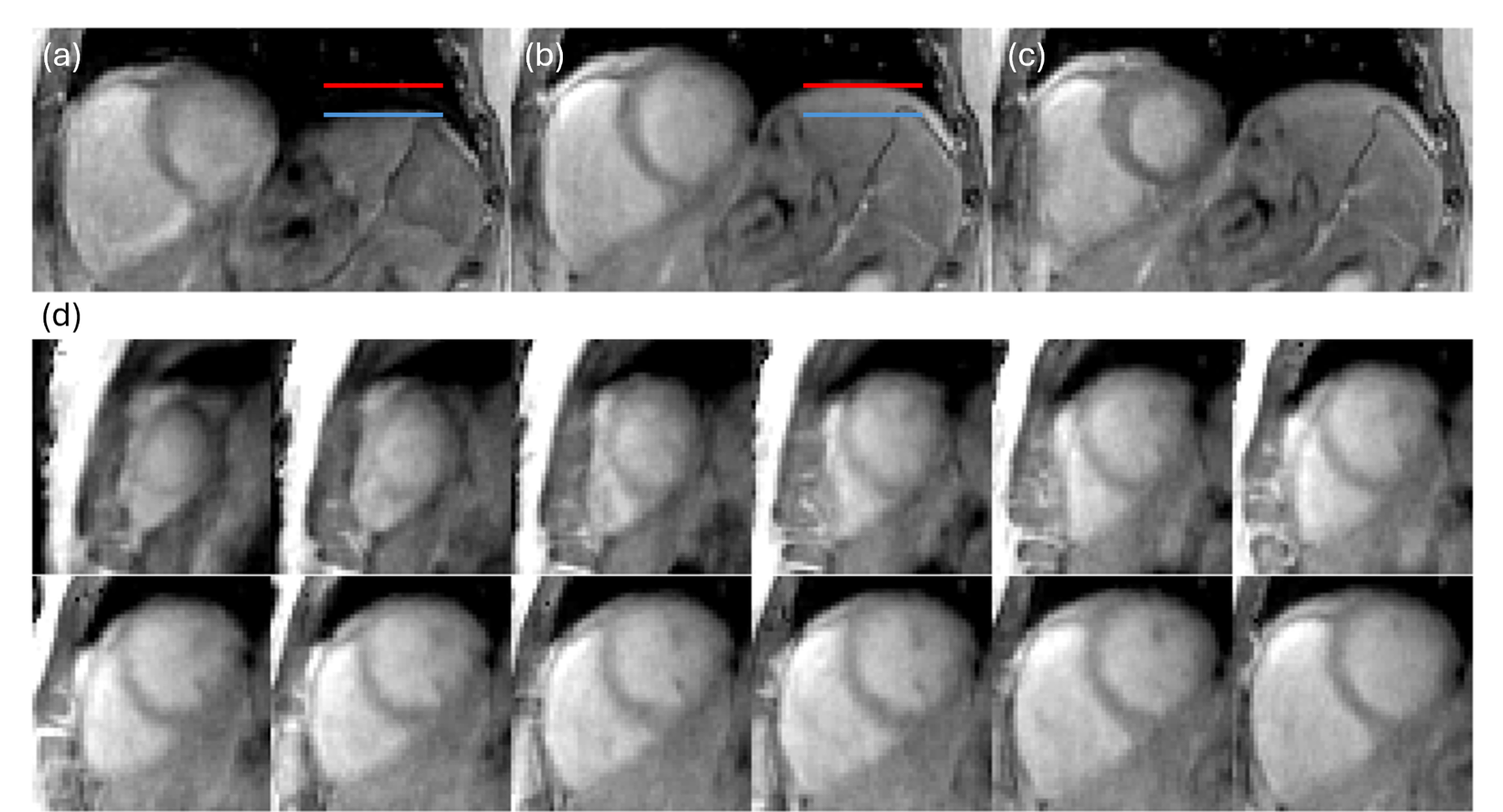}}
\caption{\label{fig:mr_motion}Three temporal frames showing respectively the end of inspiration in diastole (a) the end of expiration in diastole (b) and the systole at the end of expiration (c). (d) Slices of the reconstructed 3D volume.}
\end{figure}

The images obtained by the LTSA method shown in Fig.~\ref{fig:mr_motion} successfully capture both cardiac and respiratory motion in 3D\@. Representative 3D slices through the heart are displayed in short-axis view in Fig.~\ref{fig:mr_motion}(d). Respiratory motion can be assessed in Fig.~\ref{fig:mr_motion}(a) and (b) with the colored lines indicating the liver position at the end of inspiration (blue) and end of expiration (red). In Fig.~\ref{fig:mr_motion}(b) and (c), we also visually notice the decreased ventricular volume between the two cardiac phases (end of diastole in Fig.~\ref{fig:mr_motion}(b) vs end of systole in Fig.~\ref{fig:mr_motion}(c)).  Manual left ventricular segmentation was performed using the 3D Slicer software~\citep{fedorov_3d_2012} to assess cardiac motion. Two representative temporal frames were extracted from the dynamic reconstruction: one at the end of diastole and the other at the end of systole, to estimate the ejection fraction. We measured a healthy ejection fraction of $56\%$, within the normal range of $50\%$ to $70\%$.

\begin{figure}[ht]
  \centering
  \centerline{\includegraphics[width=\textwidth]
  {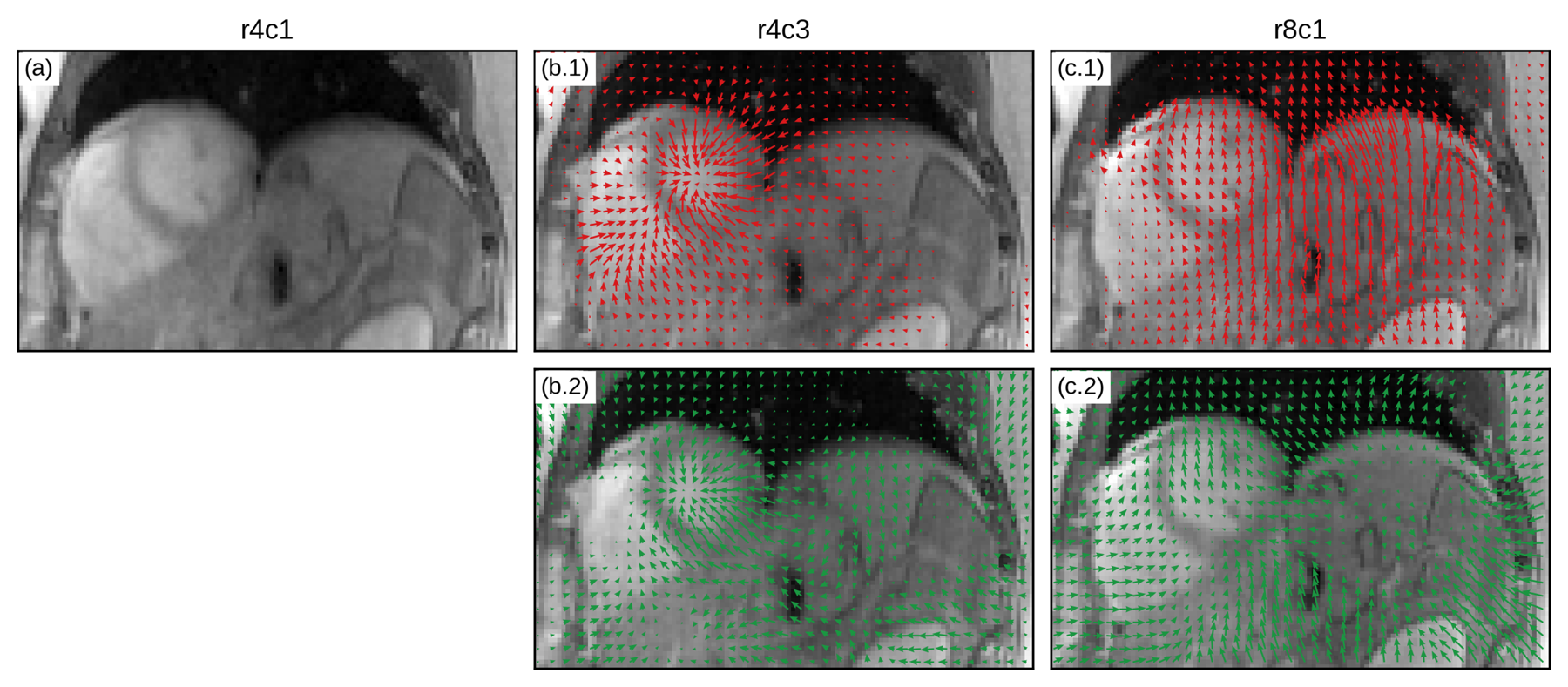}}
  \caption{\label{fig:mr_df}Displacement fields estimated from MR-based (red) and PET-based (green) registration, displayed on the MR images. (a) Reference phase (r4c1). (b) Cardiac motion only (r4c3), with the respiratory phase matched to the reference. (c) Respiratory motion only (r8c1), with the cardiac phase matched to the reference. In (b) and (c), the first row shows the MR-based field (b1, c1), the second row the PET-based field (b2, c2) and the third row both fields overlaid (b3, c3).}
\end{figure}

Figure~\ref{fig:mr_df} shows the deformation fields obtained from image registration for both MR (red vectors) and PET (green vectors, resampled in the MR FOV)\@. Figure~\ref{fig:mr_df}(b) shows the deformation between the reference phase (r4c1) and a phase (r4c3) that corresponds to the same respiratory motion phase but at the end of the systole. Although both fields appear to capture the myocardium expansion between systole and diastole, the PET-based (Fig.~\ref{fig:mr_df}(b2)) deformation show unrealistic displacement in other organs, outside the heart region. Figure~\ref{fig:mr_df}(c) illustrates a case of respiratory motion at a fixed cardiac phase. The motion vectors from MR (Fig.~\ref{fig:mr_df}(c1)) point in the superior direction across the entire region, including the heart, indicating mostly vertical motion during inspiration. In comparison, the motion vectors from PET (Fig.~\ref{fig:mr_df}(c2)) show incoherent motion, with a transversal component, and noticeable deformation in the inferior part of the right ventricle.

\begin{figure}[!ht]
  \centering
  \centerline{\includegraphics[width=\textwidth]
  {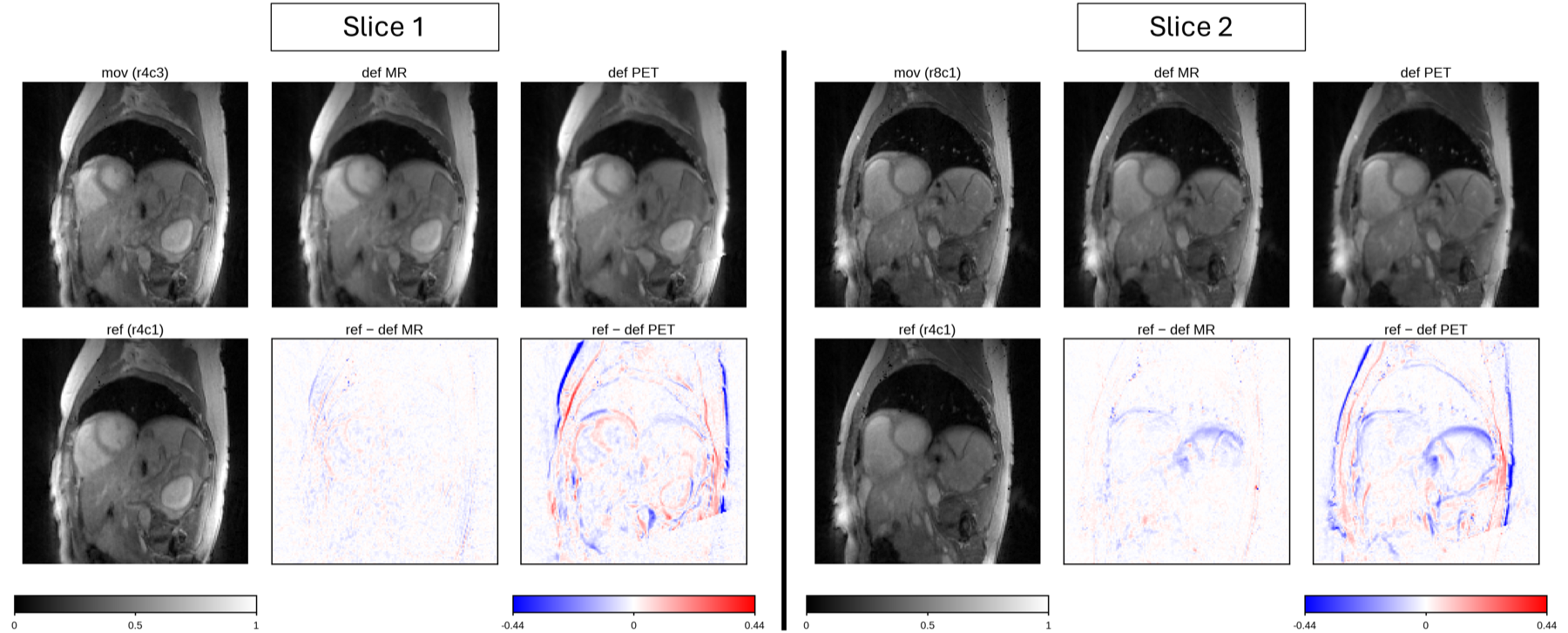}}
\caption{\label{fig:dfvs}Comparison between the deformed images from both MR- and PET-based registrations in two motion phases, cardiac motion only (left panel) and respiratory motion only (right panel), in the axial MR view. In each case, from top to bottom, the first column shows the moving image before registration and the reference image; the second column shows the deformed image using the MR-based displacement field and the difference compared to the reference image; and the third column shows the deformed image using the PET-based displacement field and the difference compared to the reference image. The NRMSE inside the body is indicated on the moving and difference images; grey: outside the PET field of view, excluded.}
\end{figure}

Figure~\ref{fig:dfvs} provides a detailed comparison of the displacement fields estimated from MR and PET and the corresponding deformed images. After warping with the MR-based displacement fields, the deformed images show closer agreement with the reference than those obtained using PET-based fields.
As expected, PET-based registration is challenged by limited anatomical details, which degrades registration accuracy. Importantly, this evaluation is enabled by the availability of high-quality MR images, which serve as a reference for assessing PET-based registration.
An analysis of the MR displacement fields obtained via their Jacobian matrices shows the deformation to be mostly concentrated around the heart-lung region. As expected, the histogram of Jacobian determinants displays a leptokurtic distribution (Pearson Kurtosis$~=~14.8$), with a global minimum value across all registrations of $0.25~>~0$ indicating invertible transformation estimations and the absence of unrealistic folding. The histogram is narrow with most of its values around $1.00$ ($\mu = 1.00$, and $\sigma = 0.04$), indicating that most of the image is not stretching nor shrinking. The histogram counts a small number of high values (maximum~$=~1.73$) as it was expected for very dissimilar cardiac phases.

Registration performance was also assessed via segmentation of the left ventricle. Two cardiac phases were studied, and their masks were compared to the reference volume. We also calculated the Dice coefficient and the $95\%$-Hausdorff distance. As the reference cardiac phase was selected in order to better mitigate the overall required displacement in the heart region, only a few cardiac phases display drastic changes in Dice and $95\%$-Hausdorff distance but results show a substantially increased Dice coefficient for dissimilar cardiac phases, increasing from $64\%$ to $85\%$ after registration and reduced Hausdorff distance from $3.76$~mm to $1.86$~mm. All other motion phases display similar improvements after registration was performed.

\subsection{Image domain PET motion correction}\label{ssec:imdom}

\begin{figure}[!ht]
  \centering
  \centerline{\includegraphics[width=\textwidth]
  {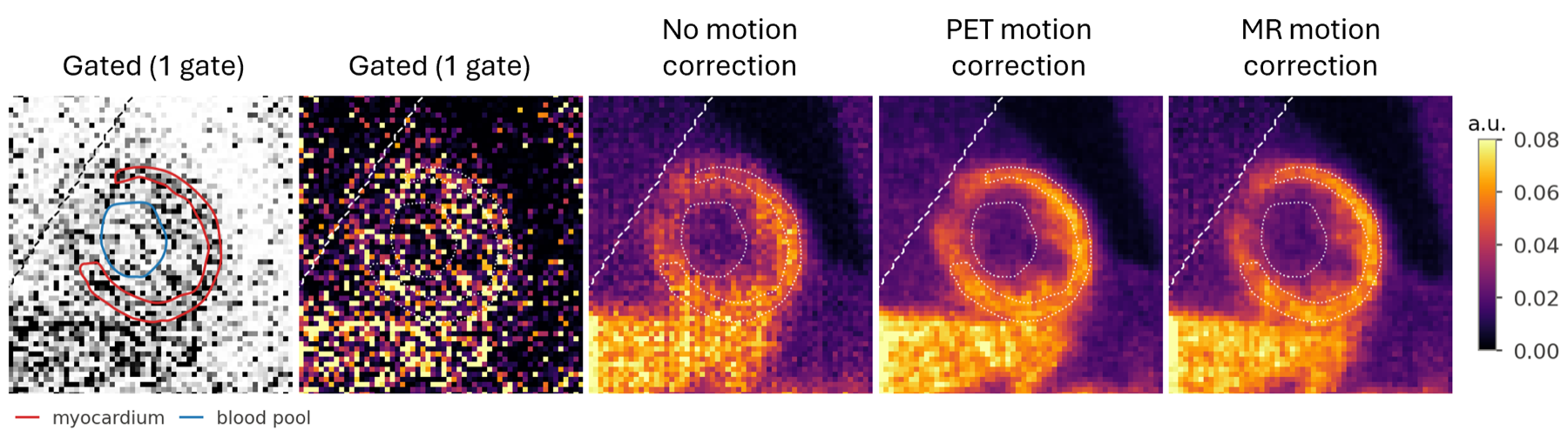}}
\caption{\label{fig:ROIs}Regions of interest of the metrics of Table~\ref{tab:invivo_metrics} (short-axis slice), drawn manually on the MR moco mean image and applied unchanged to all images. From left to right: gated reference image (r4c1) in grey scale with the myocardium (red) and blood-pool (blue) contours, the same gated image, no moco, PET moco and MR moco, with the ROI contours (dotted). The diagonal line indicates the limit of the MR FOV.}
\end{figure}

Displacement fields were applied in the image domain after gating the PET events into their corresponding motion bins. Short-axis images averaged with and without motion correction are shown in Fig.~\ref{fig:ROIs}, including the gated PET images in the reference frame (r4c1) (in two colormaps for the sake of visualizing the ROIs), the average of all gated images without motion correction (no moco), the average images after applying the displacement fields obtained from the PET-based registration (PET moco) and the average image after the displacement field (resampled in the PET FOV) obtained from the MR-based registration (MR moco)\@. The ROIs were manually drawn on the MR-based motion-corrected mean image (i.e., the last column of Fig.~\ref{fig:ROIs}) and used for all images. Note that these were estimated from a single subject and should not be interpreted statistically.
The gated reconstruction is noticeably degraded by noise due to the reduced amount of counts (blood-pool SNR of $0.7$). The motion corrected images show better definition of the myocardium at the end of diastole, as expected from the choice of the reference image. Both corrections increased the TBR ($2.12$ without correction, $2.36$ for PET moco and $2.47$ for MR moco), the CNR ($4.72$, $6.96$ and $9.16$) and the blood-pool SNR ($4.2$, $5.1$ and $6.2$), the MR-based correction giving the highest values.
The SNR and CNR/TBR measures in the different ROIs are to be found in Table~\ref{tab:invivo_metrics}.

\begin{table}[!ht]
\centering
\caption{In vivo cardiac PET/MR: quantitative metrics for each motion correction method.}
\label{tab:invivo_metrics}
\footnotesize
\setlength{\tabcolsep}{5pt}
\renewcommand{\arraystretch}{1.2}
\begin{threeparttable}
\begin{tabular}{lcccc}
\toprule
\textbf{Metric} & \textbf{Gated} & \textbf{Nomoco} & \textbf{Moco PET} & \textbf{Moco MR} \\
\midrule
\textbf{SNR Myocardium} & 0.90 & 5.15 & 7.50 & \textbf{8.39} \\
\textbf{SNR Blood Pool} & 0.67 & 4.22 & 5.10 & \textbf{6.21} \\
\textbf{TBR (Myocardium/Blood Pool)} & 1.68 & 2.12 & 2.36 & \textbf{2.47} \\
\textbf{CNR (Myocardium/Blood Pool)} & 0.46 & 4.72 & 6.96 & \textbf{9.16} \\
\bottomrule
\end{tabular}
\begin{tablenotes}[flushleft]
\footnotesize
\item SNR: mean / SD of the ROI voxels. TBR: myocardium mean / blood-pool mean. CNR: (myocardium mean $-$ blood-pool mean) / blood-pool SD.
\end{tablenotes}

\end{threeparttable}
\end{table}

\begin{figure}[!ht]
  \centering
  \centerline{\includegraphics[width=\textwidth]
  {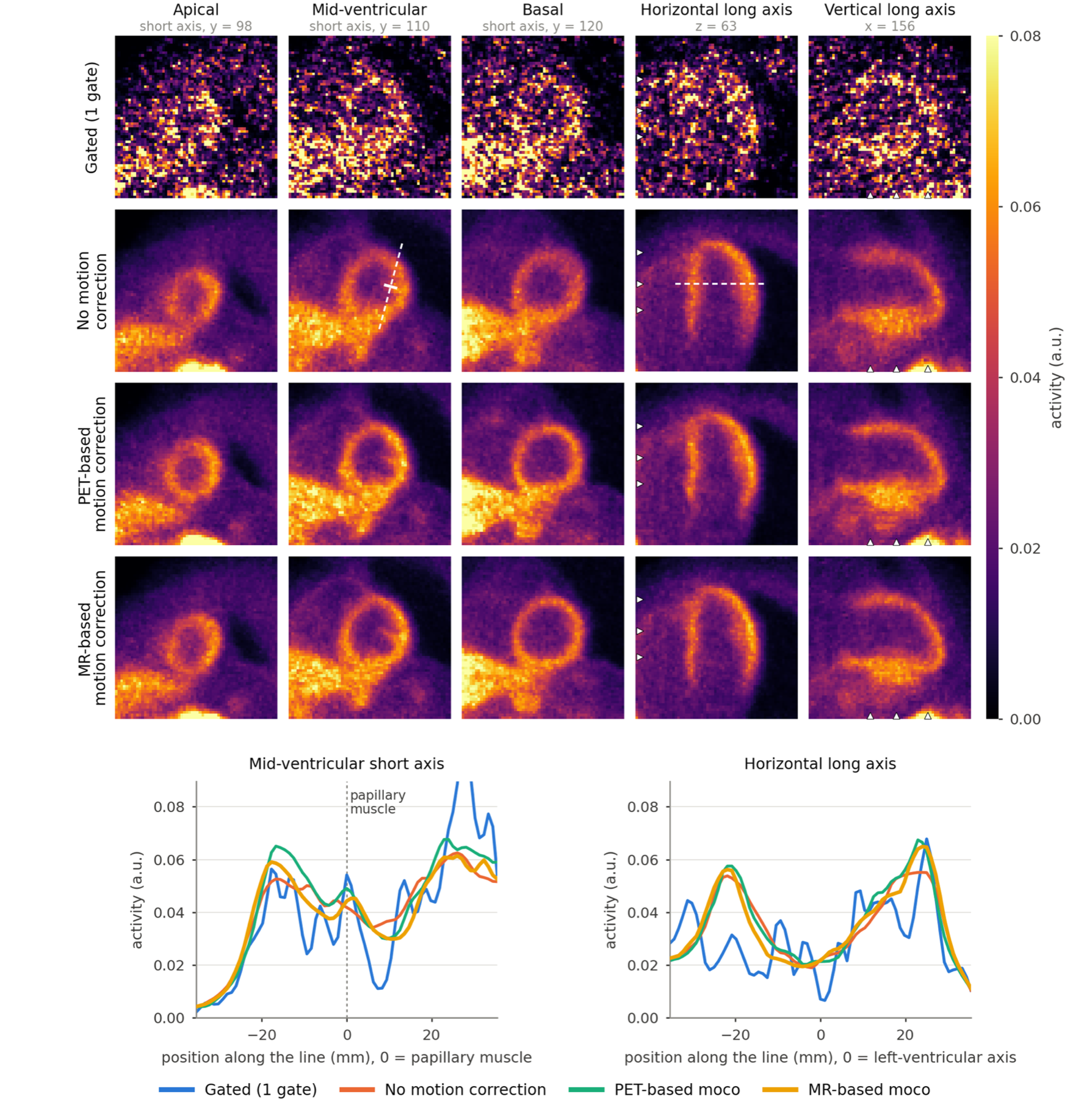}}
  \caption{\label{fig:sa_profile} Comparison of averaged images with the gated reconstruction. Rows (top to bottom): gated reconstruction, mean image averaged over all $90$ motion phases without motion correction (no moco), mean image after motion correction using displacement fields from PET-based registration (PET moco), and mean image after motion correction using displacement fields from MR-based registration (MR moco)\@. Columns (left to right): short-axis (SA) apical slice, SA mid-ventricular slice, SA basal slice, horizontal long-axis (HLA), and vertical long-axis (VLA)\@. The plots show intensity profiles along the two lines crossing the left ventricle in the mid-ventricular and HLA columns.}
\end{figure}

Figure~\ref{fig:sa_profile} shows the heart region in different views for the same set of images (gated, no moco, PET moco, and MR moco). Again, better definition in the myocardium can be spotted with the profile lines passing through the left ventricle. We note deeper valleys for the blood pool, thinner and higher peaks in the myocardium when comparing the motion corrected with the motion-degraded mean images. We can also see the papillary muscles reappear within the blood pool, which we had lost in both the motion degraded images.

\subsection{ECV maps}\label{ssec:ecv}
\begin{figure}[ht]
  \centering
  \centerline{\includegraphics[width=\textwidth]
  {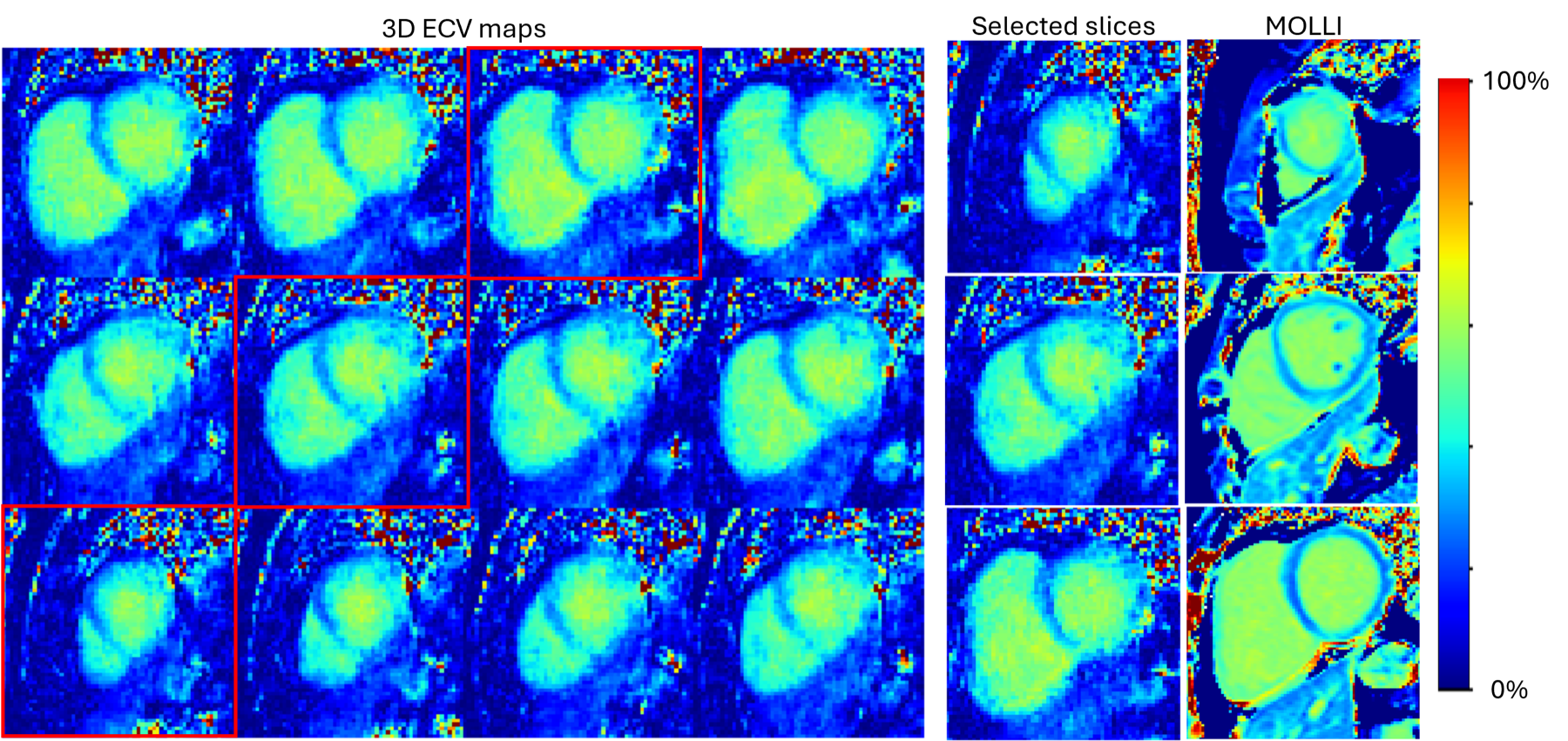}}
\caption{\label{fig:ecv}3D ECV maps obtained by the proposed method in column $1$ and comparison with the reference 2D MOLLI for the $3$ corresponding slices.}
\end{figure}

Using the same MR acquisition, we not only obtain motion fields for PET motion correction but also extract valuable quantitative biomarkers. The LTSA reconstructed images were grouped into pre- and post-contrast images based on the timing of the contrast agent injection. $T_1^*$ mapping was performed on both sets of images to calculate ECV maps. Figure~\ref{fig:ecv} presents representative ECV maps generated using the LTSA method. For comparison, ECV maps obtained using the standard 2D MOLLI sequence with breath-hold acquisitions at matching slice locations are also shown. The proposed method yields ECV measurements that show good visual agreement  with the reference 2D MOLLI.

\subsection{Numerical simulation results}\label{ssec:res_sim}
\begin{figure}[ht!]
  \centering
  \centerline{\includegraphics[width=0.58\textwidth]
  {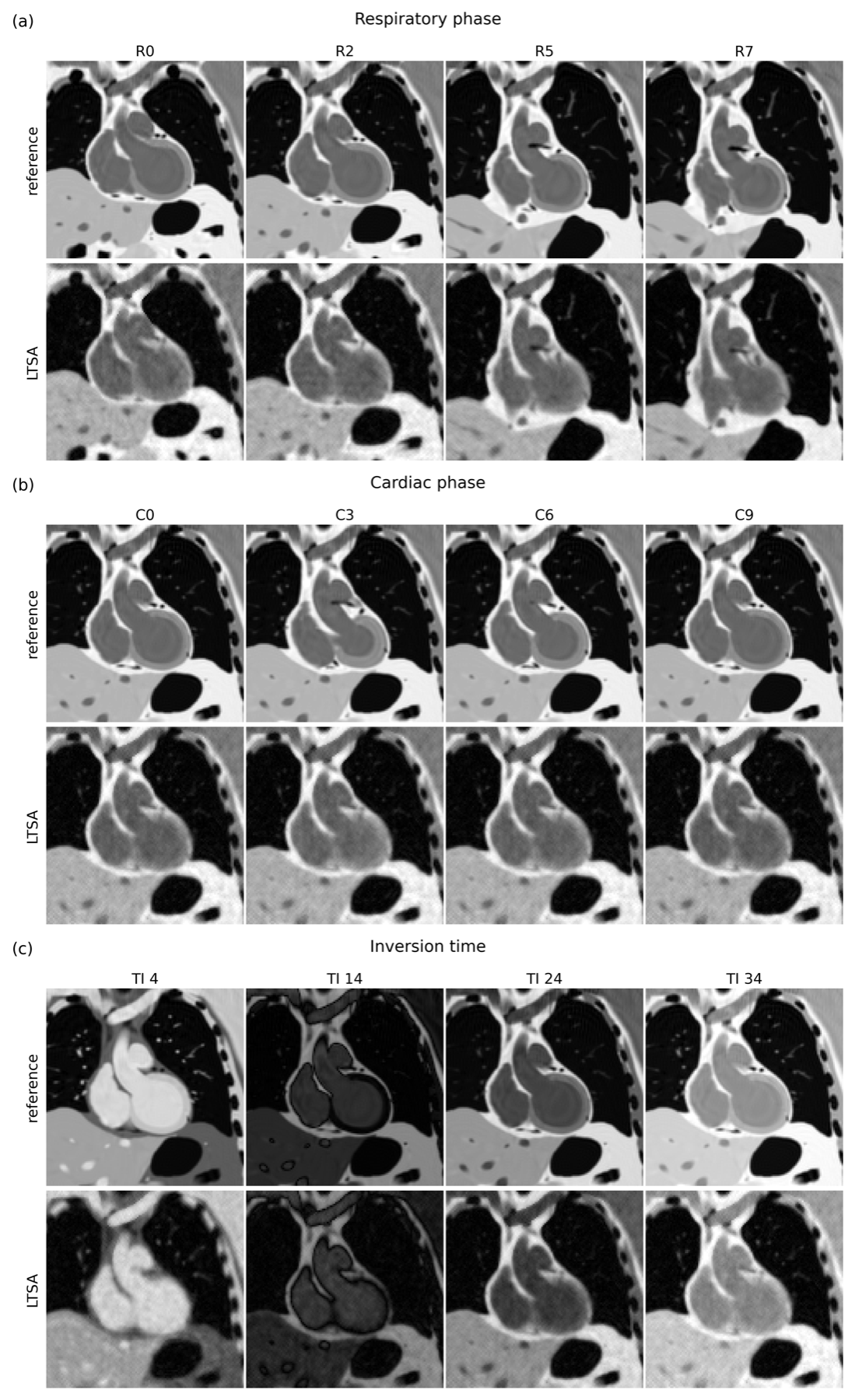}}
\caption{\label{fig:sim_mr_recon} Numerical simulation experiment: Representative dynamic images with ground truth at the top and images reconstructed by the LTSA method at the bottom. (a) to (c) shows the variations along respiratory, cardiac and inversion time, respectively.}
\end{figure}

\begin{figure}[ht!]
  \centering
  \centerline{\includegraphics[width=\textwidth]
  {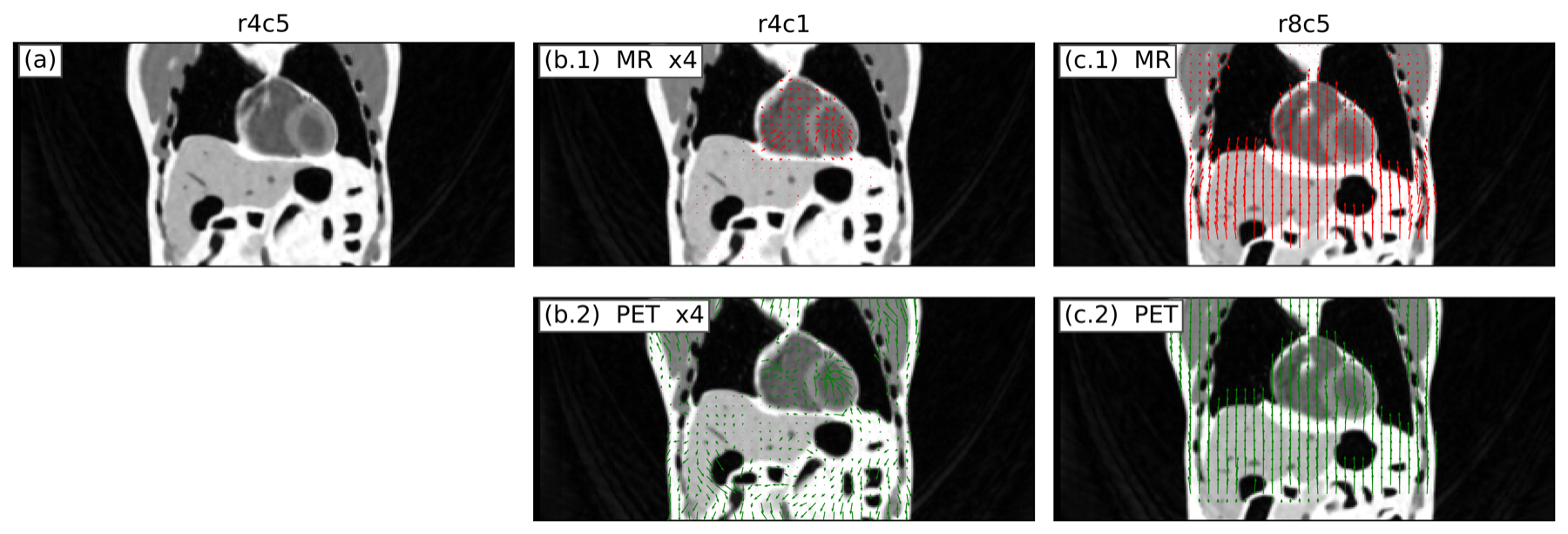}}
\caption{\label{fig:sim_fild} Numerical simulation experiment: Displacement fields estimated from MR-based (red, top) and PET-based (green, bottom) registration. (a) Reference phase. (b) Cardiac-only registration results, with the respiratory phase matched to the reference (the length of the displacement field amplified by a factor of 4 for better display). (c) Respiratory-only registration results, with the cardiac phase matched to the reference.}
\end{figure}

\begin{figure}[ht!]
  \centering
  \centerline{\includegraphics[width=\textwidth]
  {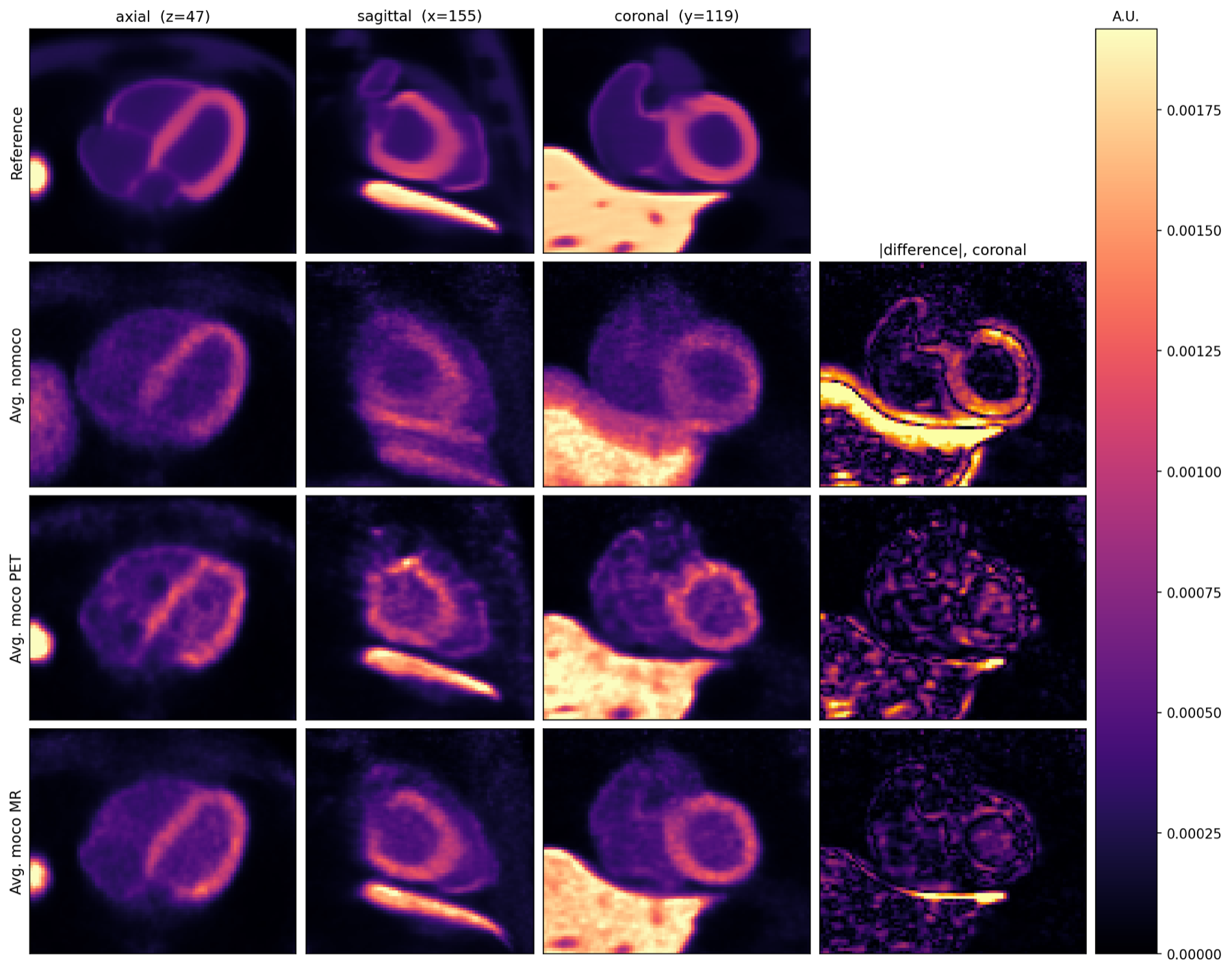}}
\caption{\label{fig:sim_moco} Numerical simulation experiment: Comparison of averaged images with and without motion correction. Rows (top to bottom): ground truth image, mean image averaged over all phases without motion correction (no moco), mean image after motion correction using displacement fields from PET-based registration (PET moco), and mean image after motion correction using displacement fields from MR-based registration (MR moco)\@. Columns (left to right): the axial-view, sagittal-view,  coronal-view, and error in the coronal-view.}
\end{figure}

\begin{figure}[ht!]
  \centering
  \centerline{\includegraphics[width=\textwidth]
  {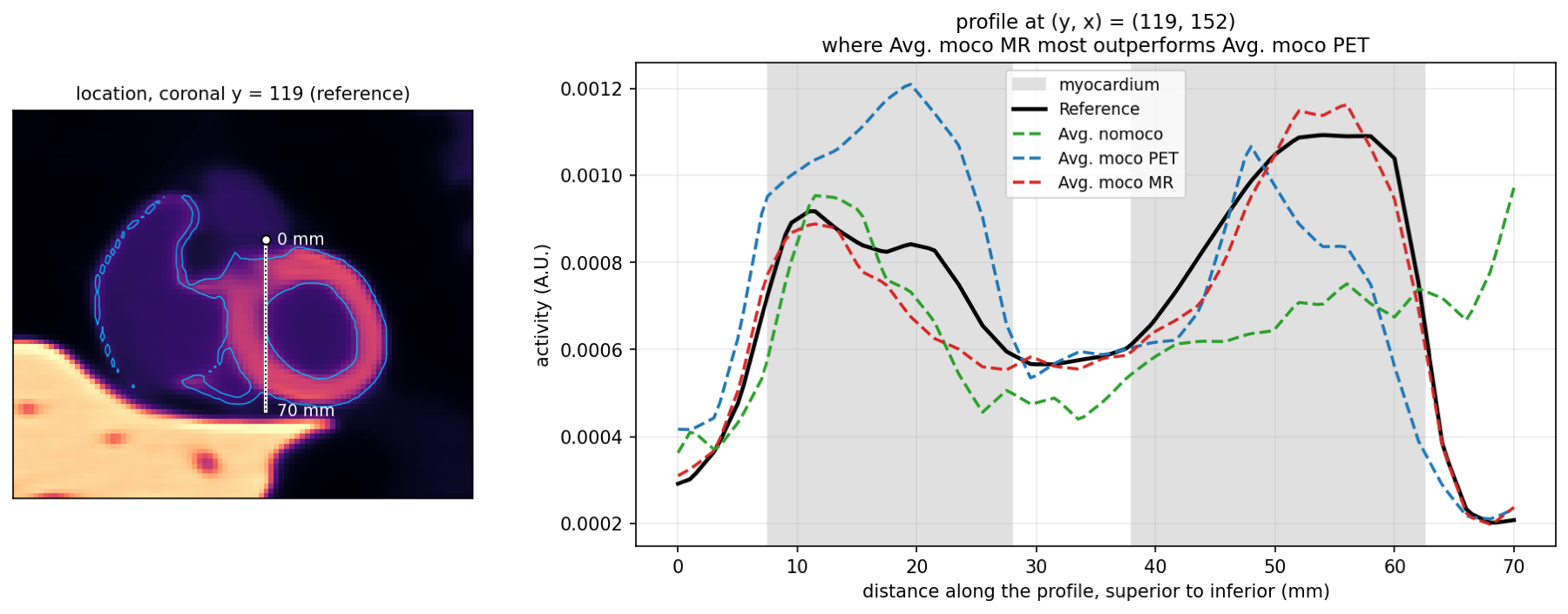}}
\caption{\label{fig:sim_profile} Numerical simulation experiment: Profile plot across the myocardium.}
\end{figure}

Figure~\ref{fig:sim_mr_recon} shows representative dynamic images reconstructed from the simulated MR data described in Section~\ref{ssec:numerical_exp} using the LTSA method. The LTSA method captured the respiratory, cardiac and contrast changes as expected. Figure~\ref{fig:sim_fild} shows the displacement fields obtained by MR and PET\@. Similar to the in vivo results, the MR-based field exhibits more physiologically plausible behavior than the PET-based field. For example, the displacement field obtained by dynamic MR was located predominantly in the heart region when only cardiac motion was involved (Fig.~\ref{fig:sim_fild}(b1)), while that by the gated-PET shows unexpected motions in the chest wall and abdominal region (Fig.~\ref{fig:sim_fild}(b2)). Figure~\ref{fig:sim_moco} shows the comparison of averaged images with and without motion correction. As can be seen in the figure, the averaged images without motion correction show significant blurring artifacts, manifested by overlapped liver signals in sagittal and coronal views.  In the axial view, blurring causes the left ventricle to exhibit reduced wall sharpness and decreased activity.  Averaged images using motion estimated from PET show reduced vertical blurring but exhibit large non-uniformity in the myocardium and artificially high uptake in the left ventricular blood pool. The averaged images obtained by the proposed method show the best image quality and the smallest error in the myocardium. The plot of the profile across the myocardium in Fig.~\ref{fig:sim_profile} shows that the proposed method best preserved the shape of the myocardium. Table~\ref{tab:sim_metrics} summarizes the quantitative comparisons of averaged PET images with and without motion correction. The proposed MR-based motion correction method achieved a smaller myocardial NRMSE ($10.80\%$ vs $16.54\%$) and higher TBR, CNR, and contrast recovery than the PET-based motion correction, with a comparable body-wide NRMSE ($20.31\%$ vs $20.25\%$).

\begin{table}[!ht]
\centering
\caption{Numerical simulation experiment: Quantitative metrics for each motion correction method.}
\label{tab:sim_metrics}
\renewcommand{\arraystretch}{1.2}
\begin{threeparttable}
\begin{tabular}{lcccc}
\toprule
\textbf{Metric} & \textbf{Reference} & \textbf{no moco} & \textbf{PET moco} & \textbf{MR moco} \\
\midrule
\textbf{NRMSE body (\%)} & 0.00 & 32.99 & \textbf{20.25} & 20.31 \\
\textbf{NRMSE myocardium (\%)} & 0.00 & 32.33 & 16.54 & \textbf{10.80} \\
\textbf{TBR} & 3.23 & 2.10 & 2.80 & \textbf{2.87} \\
\textbf{CNR} & 11.36 & 3.15 & 5.20 & \textbf{6.61} \\
\textbf{Contrast recovery (\%)} & 100.0 & 49.0 & 75.2 & \textbf{79.6} \\
\bottomrule
\end{tabular}
\end{threeparttable}
\end{table}

\section{Discussion}\label{sec:disc}
This work presents a dynamic MR-based approach to cardiac PET motion correction in simultaneous PET/MR\@. The proposed method is enabled by the LTSA-based image reconstruction which leverages the intrinsic low-dimensional manifold structure of the underlying dynamic MR signals to recover high-frame-rate dynamic MR images from continuously undersampled $(\mathbf{k},t)$-space data. The reconstructed dynamic MR images can be used to not only derive motion fields for PET motion correction but also estimate cardiac tissue properties. We demonstrated the feasibility of the proposed method by performing a simultaneous $^{18}$F-TPP$^+$ PET/MR study on a healthy subject using a 3T PET/MR scanner. Displacement fields were estimated from the LTSA reconstructed dynamic images and then applied to gated PET reconstructions to produce motion-corrected images. We compared the performance of the proposed method with the PET-based method which estimated the displacement field directly using gated PET reconstruction. The results from the in vivo experiment demonstrated improvement in the motion corrected cardiac PET images qualitatively and quantitatively, as shown in Fig.~\ref{fig:sa_profile} and Table~\ref{tab:invivo_metrics}. The ROIs in Fig.~\ref{fig:ROIs} were drawn on the MR-based motion-corrected image, which may favor the MR-based correction in Table~\ref{tab:invivo_metrics}. To further validate the performance of the proposed method, we carried out a numerical simulation study using the XCAT software with realistic PET/MR signal models and motion models. The results in Figs.~\ref{fig:sim_moco} and~\ref{fig:sim_profile} and Table~\ref{tab:sim_metrics} show that the proposed method achieved cardiac PET motion correction with a body-wide error comparable to, and a myocardial error smaller than, that of the PET-based method when compared with the ground truth. Besides cardiac PET motion correction, the proposed method produced 3D ECV maps from the in vivo experiment with a free-running continuous MR acquisition. The 3D ECV maps show visually good agreement with the reference 2D MOLLI method with a breath-holding acquisition.

Despite the promise of the proposed method demonstrated in this feasibility study, the current work has noticeable limitations. First, the motion correction was performed in the image domain after gated PET reconstruction, which has known issues, including low-SNR in gated PET images, interpolation bias, residual attenuation mismatch in the heart, and may not preserve quantitative PET activity. Our current work also omitted scatter correction. A better approach is incorporating the estimated motion field into the PET image reconstruction from the sinogram or list-mode data with full-fledged scatter correction. Extending the proposed method this way requires a significant amount of technical development, validation, and comparison and is beyond the scope of the current work. Also note that the PET tracer used here (i.e., $^{18}$F-TPP$^+$) may not represent the behavior of more commonly used clinical cardiac tracers. We will pursue this direction in future work.

 Second, the feasibility study of this work only involved one healthy subject with normal EKG rhythm and breathing condition. The ability of the proposed method to capture and compensate irregular physiological motions should be further tested in patients with arrhythmia or irregular breathing patterns. The potential benefits of the proposed method in improving PET quantitation of the myocardium and reducing liver activity overlapping (e.g., as shown in the numerical simulation results Fig.~\ref{fig:sim_moco})  should be tested in a large cohort of patients and healthy subjects. In addition, this current work only shows the feasibility of obtaining 3D cardiac ECV maps along with the motion field estimation by showing qualitative comparison with the reference 2D MOLLI method. Our recent work~\citep{lee2026free} reports quantitative comparison of the 3D ECV maps obtained by the same MR acquisition and reconstruction as in this work with 2D MOLLI via Bland-Altman analysis and regional myocardial segmentation. Nevertheless, the robustness of the proposed method should be tested in a large cohort of subjects.

 Lastly, the computation demand of our current implementation is high. The LTSA image reconstruction took most of the computation time, which was about $6$~h per coil on one GPU (NVIDIA A100), the coils being reconstructed simultaneously on separate GPUs, with a GPU memory usage of about 20~GB\@. The processing time for $T_1^*$ fitting, PET reconstruction, and image registration over all motion phases was about $30$~min, $30$~min, and $10$~min, respectively, when parallelized over 32 CPU threads. The total processing time was about $7$~h when the tasks were parallelized on 4 GPUs and 32 CPU threads, which is not practical for a routine clinical workflow. The computation time of the LTSA image reconstruction can be significantly shortened by combining multi-coil data before image reconstruction and by using a pseudo-radial trajectory on a Cartesian grid. The PET image reconstruction can be significantly accelerated by parallel computation on GPUs~\citep{Najmaoui2025b}. We will explore these options in future work.

\section*{Conclusion}\label{sec:conclu}
We proposed an MR-based PET motion correction method using manifold learning-based dynamic MR imaging simultaneously estimating motion fields and 3D ECV maps. We demonstrate the feasibility of the approach using a $^{18}$F-TPP$^+$ PET/MR study on a healthy subject. The results suggest the potential of LTSA-based dynamic MR for deriving motion fields for PET correction, but validation in larger cohorts and with independent motion/quantitative PET references is required.

\section*{Compliance with ethical standards}\label{sec:ethics}
The experiments performed in this study were approved by the local institutional review board (IRB) at Massachusetts General Hospital (protocol number: 2016P002123) and the subject provided informed consent. The research was conducted in accordance with the principles embodied in the Declaration of Helsinki and in accordance with local statutory requirements.

\appendix

\section{LTSA-based image reconstruction with sparsity constraints}\label{app:l1_ltsa}
The non-convex optimization problem in Eq.~\eqref{eq:LTSA_loss} can be solved using a nested variation of the ADMM~\citep{boyd_distributed_2010} algorithm as follows, where we use subscripts ``out'' and ``in'' to refer to variables of the outer and inner ADMM loops:
\begin{align}
    \begin{split}
        \mathbf{T}^{(k+1)} \ = \ & \arg \min_{\mathbf{T}} \frac{1}{2}\left\| \mathbf{\Omega}\left(\mathbf{F}_s \sum_{q=1}^Q \mathbf{T}\mathbf{L}_q^{(k)} \mathbf{\Phi}_q^{\text{T}} \mathbf{\Pi}_q\right) - \boldsymbol{d}\right\|_2^2 + \frac{\mu_T}{2}\Vert \mathbf{T} \Vert_F^2 \\
        &+ \frac{\rho_{\mathrm{out}}}{2} \Vert \boldsymbol{\mathcal{D}}(\mathbf{T}\mathbf{L}^{(k)}) - \mathbf{G}_{\mathbf{T}}^{(k)} + \boldsymbol{\eta}_{\mathrm{out}}^{(k)}\Vert_F^2,
    \end{split} \label{eq:LTSA_admm_out_T} \\
    \begin{split}
        \mathbf{L}^{(k+1)} \ = \ & \arg \min_{\mathbf{L}} \frac{1}{2}\left\| \mathbf{\Omega}\left(\mathbf{F}_s \sum_{q=1}^Q \mathbf{T}^{(k+1)}\mathbf{L}_q \mathbf{\Phi}_q^{\text{T}} \mathbf{\Pi}_q\right) - \boldsymbol{d}\right\|_2^2 + \lambda_{L} \Vert \operatorname{vec}( \mathbf{L})\Vert_1 + \frac{\mu_L}{2}\Vert \mathbf{L} \Vert_F^2 \\
        & + \frac{\rho_{\mathrm{out}}}{2} \Vert \boldsymbol{\mathcal{D}}(\mathbf{T}^{(k+1)}\mathbf{L}) - \mathbf{G}_{\mathbf{T}}^{(k)} + \boldsymbol{\eta}_{\mathrm{out}}^{(k)}\Vert_F^2,
    \end{split} \label{eq:LTSA_admm_out_L} \\
    \begin{split}
        \mathbf{G}_{\mathbf{T}}^{(k+1)} \ = \ &\boldsymbol{\mathcal{S}}_{\lambda_T / \rho_{\mathrm{out}}}( \boldsymbol{\mathcal{D}}(\mathbf{T}^{(k+1)}\mathbf{L}^{(k+1)}) + \boldsymbol{\eta}_{\mathrm{out}}^{(k)}),
    \end{split}\label{eq:LTSA_admm_out_G}  \\
    \begin{split}
        \boldsymbol{\eta}_{\mathrm{out}}^{(k+1)} \ = \ &\boldsymbol{\eta}_{\mathrm{out}}^{(k)} + \boldsymbol{\mathcal{D}}(\mathbf{T}^{(k+1)}\mathbf{L}^{(k+1)}) - \mathbf{G}_{\mathbf{T}}^{(k+1)},
    \end{split}\label{eq:LTSA_admm_out_eta}
\end{align}

where $\mathbf{G}_{\mathbf{T}}$ is the augmented Lagrangian split variable, $\boldsymbol{\eta}_{\mathrm{out}}$ is the dual variable, $\rho_{\mathrm{out}}$ is a scalar relaxation parameter, and $\boldsymbol{\mathcal{S}}_{\lambda_T / \rho_{\mathrm{out}}}$ is a soft-thresholding operator with threshold $\nicefrac{\lambda_T}{\rho_{\mathrm{out}}}$. The optimization problem in Eq.~\eqref{eq:LTSA_admm_out_T} is convex and can be solved using the conjugate gradient method. Eqs.~\eqref{eq:LTSA_admm_out_G} and~\eqref{eq:LTSA_admm_out_eta} have a closed-form solution.

The update of $\mathbf{L}$ in Eq.~\eqref{eq:LTSA_admm_out_L} is performed using a nested ADMM, resulting in the following updates:
\begin{align}
    \begin{split}
        \mathbf{L}^{(k+1,l+1)} \ = \ &\arg \min_{\mathbf{L}} \frac{1}{2}\left\| \mathbf{\Omega} \left(\mathbf{F}_s \sum_{q=1}^Q \mathbf{T}^{(k+1)}\mathbf{L}_q \mathbf{\Phi}_q^{\text{T}} \mathbf{\Pi}_q\right) - \boldsymbol{d}\right\|_2^2 + \frac{\mu_L}{2}\Vert \mathbf{L} \Vert_F^2 \\
        &+ \frac{\rho_{\mathrm{in}}}{2} \Vert \mathbf{L} - \mathbf{G}_{\mathbf{L}}^{(k+1,l)} + \boldsymbol{\eta}_{\mathrm{in}}^{(k+1,l)}\Vert_F^2 + \frac{\rho_{\mathrm{out}}}{2} \Vert \boldsymbol{\mathcal{D}}(\mathbf{T}^{(k+1)}\mathbf{L}) - \mathbf{G}_{\mathbf{T}}^{(k)} + \boldsymbol{\eta}_{\mathrm{out}}^{(k)}\Vert_F^2,
    \end{split} \label{eq:LTSA_admm_in_L}\\
    \mathbf{G}_{\mathbf{L}}^{(k+1,l+1)} \ = \ &\boldsymbol{\mathcal{S}}_{\lambda_L / \rho_{\mathrm{in}}}( \mathbf{L}^{(k+1,l+1)} + \boldsymbol{\eta}_{\mathrm{in}}^{(k+1,l)}), \\
    \boldsymbol{\eta}_{\mathrm{in}}^{(k+1,l+1)} \ = \ &\boldsymbol{\eta}_{\mathrm{in}}^{(k+1,l)} + \mathbf{L}^{(k+1,l+1)} - \mathbf{G}_{\mathbf{L}}^{(k+1,l+1)}.
\label{eq:LTSA_admm_in}
\end{align}
The first sub-problem (Eq.~\eqref{eq:LTSA_admm_in_L}) can be readily solved using a conjugate gradient approach while the other updates have a closed-form solution.

\section{\texorpdfstring{$T_1$}{T1} mapping}\label{app:t1_mapping}
Joint $T_1$/$B_1$ mapping was performed as described by~\citet{han_freebreathing_2022}, on the reconstruction to provide contrast enhanced images, with the objective of increasing registration performance. The following fitting model was used, using the variable projection method to isolate nonlinearity components. Basis functions were synthesized using the Bloch equation simulation on a grid of $T_1$ and $B_1$ values. For each respiratory phase, voxel-by-voxel fitting was performed to select the $T_1$/$B_1$ pair that best fitted the data. Even though $T_1$ values vary over time in the post-contrast acquisition, a constant $T_1$ evolution model was assumed to simplify the process.
\begin{equation}
     \mathbf{S}[n] = \mathbf{A} \exp \left( -\frac{n T_{R, 0}}{T_{1}^*} \right) + \mathbf{B} = \mathbf{A} \mathbf{E}_{T_1^*}^n + \mathbf{B},
\label{eq:t1_fitting}
\end{equation}

where $n \in \left\{ 0,\dots,  N_{TI} - 1 \right\}$ is the inversion time (TI) index, $\mathbf{S}$ is the complex signal (combined over coils), $N_{TI}$ is the total number of TIs between two inversion pulses, $T_{R,0}$ is the frame duration (i.e., the number of lines per frame multiplied by the TR), and $\mathbf{A}$, $\mathbf{B}$ are linear parameters to fit. For varying values for $T_1^*$, i.e.\ for fixed $\mathbf{E}_{T_1^*}$ in Eq.~\eqref{eq:t1_fitting}, the model was fitted and solved over linear parameters $\mathbf{A}$ and $\mathbf{B}$. The $T_1^*$ yielding the minimum overall cost in Eq.~\eqref{eq:t1_loss} was selected along with its corresponding $\mathbf{A}$ and $\mathbf{B}$.
\begin{align}
     \mathbf{A}^*, \mathbf{B}^* & = \arg\min_{\mathbf{A}, \mathbf{B}}\textstyle \sum_n \left( \mathbf{S}[n] - (\mathbf{A} \mathbf{E}_{T_{1}^*}^n + \mathbf{B}) \right)^2,
     \label{eq:t1_loss} \\
     & \text{with } \mathbf{E}_{T_{1}^*} = \exp\left(-\frac{T_{R, 0}}{T_{1}^*}\right)
\end{align}

\FloatBarrier

\end{document}